\documentclass[aps,pra,preprint,superscriptaddress,longbibliography]{revtex4-2}
\usepackage[utf8]{inputenc}
\usepackage{amsmath,amssymb,bm,graphicx,booktabs}
\usepackage[colorlinks=true,citecolor=blue,linkcolor=blue,urlcolor=blue]{hyperref}
\graphicspath{{figures/}}
\newcommand{\Tr}{\operatorname{Tr}}
\newcommand{\ii}{\mathrm{i}}
\newcommand{\dd}{\mathrm{d}}
\begin{document}
\raggedbottom

\title{Population and phase contributions to history-dependent electronic entanglement in model diatomic molecules}

\author{Daniel Vieira}
\email{daniel.vieira@udesc.br}
\affiliation{Departamento de F\'isica, Programa de P\'os-Gradua\c{c}\~ao em F\'isica, Universidade do Estado de Santa Catarina, Joinville, SC, Brazil}

\date{\today}

\begin{abstract}
In a driven molecule, successive passages through the same internuclear
separation, with the same velocity, can find the electrons in different
states. We study this history dependence in one-dimensional models of
$\mathrm{H}_2$ and $\mathrm{LiH}$ driven by a sinusoidal modulation of the
internuclear separation, quantifying the spatial entanglement of the
electron pair conditioned on both electrons remaining in the molecular
region. Under rapid driving, the conditional state departs from the
instantaneous ground state while the probability of finding both electrons
in that region remains high. Between two successive cycles, both the
populations of the instantaneous eigenstates and the conditional entropy
change at the same geometry. To determine how much of this entropy
difference the population redistribution explains, we expand the two states
in a common instantaneous eigenbasis, which reproduces their entropy
difference to within about $1\%$, and exchange their coefficient magnitudes
and relative phases separately. In $\mathrm{H}_2$, updating the populations alone accounts for most of the
entropy increase at every sampled point of the cycle. In $\mathrm{LiH}$,
the same update underestimates the increase early in the cycle and
overestimates it at intermediate times, when the phase update partially
cancels it. Applying
the same phase replacement with the populations of each cycle held fixed
shows that population redistribution can reverse the sign of the entropy
response in $\mathrm{H}_2$ and substantially change its magnitude in
$\mathrm{LiH}$.

\end{abstract}

\maketitle
\section{Introduction}
\label{sec:introduction}

Quantum information theory quantifies the entanglement of a
bipartite pure state through the von Neumann entropy of either
reduced density matrix~\cite{Horodecki2009}. In a molecule, the choice of
subsystems determines which electronic correlations this entropy
probes~\cite{Tichy2011,AlivertiPiuri2024}. Choosing molecular or atomic
orbitals as subsystems, for example, has yielded insight into the
electronic correlations underlying chemical
bonds~\cite{Ding2021,Ding2023,Ding2026}. A particle partition gives
access to a different physical question: how does the motion of the
nuclei affect the spatial entanglement between electrons?

We examine this question in one-dimensional models of $\mathrm{H}_2$
and $\mathrm{LiH}$. Both electrons of $\mathrm{H}_2$ are treated
explicitly. For $\mathrm{LiH}$, the lithium core enters through an
effective potential, leaving two active valence electrons. In both
models the electrons form a spin singlet, and we quantify their
spatial entanglement through the one-electron reduced density matrix.
Its eigenvalues are the natural occupations~\cite{Piris2024}, whose
distribution determines the spatial entanglement entropy. Studies
of interacting fermions and two-electron nanostructures illustrate
how sensitively entanglement can depend on spatial
confinement~\cite{FrancaCapelle2008,CoeFrancaDAmico2010}. Previous
studies have followed electronic entanglement along molecular
dissociation coordinates~\cite{Esquivel2011}, examined its spatial
dependence in a model hydrogen molecule~\cite{Christov2023}, and
traced its evolution in two-electron atoms prepared in superpositions
of energy eigenstates~\cite{Osenda2008}. A periodically driven
molecule lets us bring geometry and electronic history into the same
comparison. One cycle later, the nuclei return to the same separation
with the same relative velocity, and we can examine what has changed
in the entanglement between the electrons.

Rapid driving introduces a further complication. As the nuclei move,
electronic amplitude can spread beyond the molecular region. We
therefore track the probability $Q_2$ of finding both electrons
in that region and the spatial entanglement of the corresponding
conditional state. We construct this state by restricting the wave
function to configurations in which both electrons are inside the
region and then normalizing it. This allows us to follow changes
in the correlations of the selected pair while $Q_2$ is still high.

The spatial selection requires some care when electrons can escape.
Both outgoing amplitude and the tails of bound states can extend
beyond the chosen region. The value of $Q_2$ therefore depends on
where the boundary is placed and on the time available for
propagation. Related studies of two-particle escape also illustrate
the role of the analysis region~\cite{Dobrzyniecki2021}. We use a
complex absorbing potential near the edges of the numerical
grid~\cite{Muga2004}. Particle-number-resolved formulations can follow
the system through successive particle
losses~\cite{SelstoKvaal2010,Kvaal2011,Selsto2021}. Our observable
concerns the two-electron sector and measures joint occupancy within
a finite region. A complementary question in photoionization concerns
the entanglement between an emitted electron and the residual
ion~\cite{Ruberti2024,Koll2026,Nandi2024,Laurell2025,Makos2025,Mao2026}.
In that setting, electronic preparation can influence both localization
and directional emission~\cite{Sansone2010,Shobeiry2024}.

In a molecule undergoing ionization, nuclear motion, electron
correlation, and emission can influence one
another~\cite{Martin2026,Eckart2024,Ruberti2022}. Nonadiabatic
molecular dynamics and exact factorization provide frameworks for
describing coupled electron--nuclear
evolution~\cite{Bircher2017,Takatsuka2021,Abedi2012,Ibele2024},
and systematic benchmarks assess how well approximate descriptions
capture that evolution~\cite{Cigrang2025}. Calculations have examined
how moving nuclei affect ionization~\cite{Bello2021} and how electronic
preparation affects subsequent nuclear motion~\cite{Fransen2025}.
Experiments have also probed long-lived electronic coherences and
entangled electron--nuclear wave
packets~\cite{Kaufman2023,Mogol2024}. For our comparison, prescribing
a sinusoidal variation of the internuclear separation ensures that
each full-amplitude cycle subjects the evolving electrons to the same
time-dependent Hamiltonian.

We first compare the conditional state with the electronic ground
state at the instantaneous internuclear separation, subject to the
same spatial selection. At the lower driving frequency, the conditional
entropy closely follows the static ground-state reference in
$\mathrm{H}_2$, while small deviations persist in $\mathrm{LiH}$.
Under rapid driving, the conditional ground-state fidelity can fall
substantially while the probability of finding both electrons in the
molecular region remains high. We then examine the entropy difference
between successive cycles by expanding the two electronic states in
a common instantaneous eigenbasis. Reconstructions with 500 spatial
singlets reproduce the cycle-to-cycle entropy difference to within
about $1\%$. The reconstructed states allow us to ask how much of
that difference is recovered by updating the populations and how
much the subsequent phase update changes the result. To our
knowledge, population and phase contributions to the history
dependence of electronic entanglement have not  been
separated in this way. In
$\mathrm{LiH}$ the population update alone can either underestimate
or overestimate the entropy increase. We also exchange the phases
while holding the earlier populations fixed to determine how the
entropy response depends on the order of the two replacements.

\section{Formalism and background}
We consider a one-dimensional system of two interacting electrons
with coordinates $x_1$ and $x_2$, and two nuclei at prescribed
positions $X_L(t)$ and $X_R(t)$. Atomic units are used throughout,
with $\hbar=m_e=|e|=4\pi\varepsilon_0=1$. The electronic
Hamiltonian is
\begin{equation}
\mathcal{H}(t)=\sum_{i=1}^2\left[-\frac12\partial_{x_i}^2+v_{\mathrm{ext}}(x_i,t)\right]+w(x_1-x_2)+V_{NN}[R(t)],
\label{eq:H}
\end{equation}
where $R(t)=|X_R(t)-X_L(t)|$ and
\begin{align}
v_{\mathrm{ext}}(x_i,t)&=-\frac{1}{\sqrt{(x_i-X_L)^2+b}}-\frac{1}{\sqrt{(x_i-X_R)^2+a}},\\
w(r)&=\frac{1}{\sqrt{r^2+c}},\\
V_{NN}(R)&=\frac{1}{\sqrt{R^2+a+b-c}}.
\label{eq:nn}
\end{align}
  The parameters $a$, $b$, and $c$ control the two electron--ion potentials and the electron--electron interaction, respectively, and the denominator of Eq.~\eqref{eq:nn} must remain positive. In particular, the choice $a=b$ defines the homonuclear model, whereas
$a\ne b$ describes inequivalent ionic centers and hence
a heteronuclear model. The electron--electron softening
parameter $c$ need not equal $a$ or $b$. The labels $L$ and $R$ identify the two centers.

Specifically, we consider two effective one-dimensional molecular models,
representing $\mathrm{H}_2$ and $\mathrm{LiH}$, in which only
the two valence electrons are treated explicitly. For
$\mathrm{H}_2$, these are the two electrons of the molecule,
whereas for $\mathrm{LiH}$ the lithium $1s$ core is incorporated
into an effective ionic potential. For $\mathrm{H}_2$ we adopt a symmetric soft-Coulomb
parametrization  adopted by Wagner et al.~\cite{Wagner2012}, and for LiH  the heteronuclear
parametrization of Tempel, Mart\'inez, and Maitra~\cite{Tempel2009}, with
\begin{equation}
(a,b,c)_{\mathrm{H}_2}=(1,1,1)\ \mathrm{bohr}^2 ,
\qquad
(a,b,c)_{\mathrm{LiH}}=(0.7,2.25,0.6)\ \mathrm{bohr}^2.
\label{eq:model_parameters}
\end{equation}
In the heteronuclear model the Li center is at $X_L=-R/2$ and H at $X_R=R/2$. The Li $1s$ core is not propagated explicitly: the weaker left-hand potential represents the effective attraction acting on a valence electron, so both centers have effective charge $+1$. The parameters in Ref.~\cite{Tempel2009} were chosen to reproduce
the ionization-potential difference of the physical
three-dimensional H and Li atoms,
$\Delta I=I_{\mathrm H}-I_{\mathrm{Li}}\simeq0.3$~hartree.
The model values, $I_{\mathrm H}\simeq0.776$ and
$I_{\mathrm{Li}}\simeq0.476$~hartree, preserve this difference
while exceeding the corresponding three-dimensional values,
approximately $0.500$ and $0.198$~hartree. These larger absolute
values avoid excessively diffuse atomic densities with the
one-dimensional soft-Coulomb interaction. 

The initial state is the normalized electronic ground state at the
equilibrium separation $R_0$ of each model, prepared by
imaginary-time propagation. We obtain $R_0$ from a quadratic fit to
the total ground-state energy near its minimum. For $\mathrm{H}_2$, the
fit gives $R_0=1.600$~bohr, in agreement with the value reported by
Wagner et al.~\cite{Wagner2012}. For $\mathrm{LiH}$, the fit gives
$R_0=1.544$~bohr, close to the equilibrium separation  reported for the model of Tempel et al.~\cite{Tempel2009}.
Using the fitted curvatures and the corresponding nuclear reduced
masses, we obtain harmonic angular frequencies of $\omega_\mathrm{vib} =0.01346$~a.u.
for $\mathrm{H}_2$ and $0.00614$~a.u. for $\mathrm{LiH}$.
These frequencies provide a reference scale for the prescribed drive.
The electrons are in a spin singlet, so the spatial wave function satisfies $\Psi_2(x_1,x_2)=\Psi_2(x_2,x_1)$; since the Hamiltonian is spin independent, this symmetry is preserved during propagation. No external electric field is applied: the electronic drive comes entirely from the time-dependent ionic potentials. For prescribed nuclei, $V_{NN}$ contributes only a global electronic phase, but we retain it for consistent total energies.

\subsection{Finite-duration nuclear forcing}
We prescribe a symmetric motion of the two ionic centers about
the origin, $X_L(t)=-R(t)/2$ and $X_R(t)=R(t)/2$, by modulating
the internuclear separation according to
\begin{equation}
R(t)=R_0+A f(t)\sin(\omega t),\qquad 0\le t\le t_f.
\label{eq:R}
\end{equation}
Writing $T=2\pi/\omega$, $t_f=NT$, and $t_r=N_rT$, the envelope is
\begin{equation}
f(t)=\begin{cases}
\sin^2[\pi t/(2t_r)],&0\le t<t_r,\\
1,&t_r\le t\le t_f-t_r,\\
\sin^2[\pi(t_f-t)/(2t_r)],&t_f-t_r<t\le t_f.
\end{cases}
\label{eq:f}
\end{equation}
Here $N,N_r$ are positive integers with $2N_r\le N$ and $0<A<R_0$. The full-amplitude interval lasts $(N-2N_r)T$. Both endpoint velocities vanish, and $R(0)=R(t_f)=R_0$. The prescribed variation of $R(t)$ acts as a parametric drive of the
electronic Hamiltonian. We treat $\omega$ as a free parameter,
independent of the harmonic vibrational frequency $\omega_{\mathrm{vib}}$
of each model; the relation between the two is discussed in
Sec.~\ref{sec:occupancy_end}.

\begin{figure}[htbp]
\centering
\includegraphics[width=0.6\textwidth]{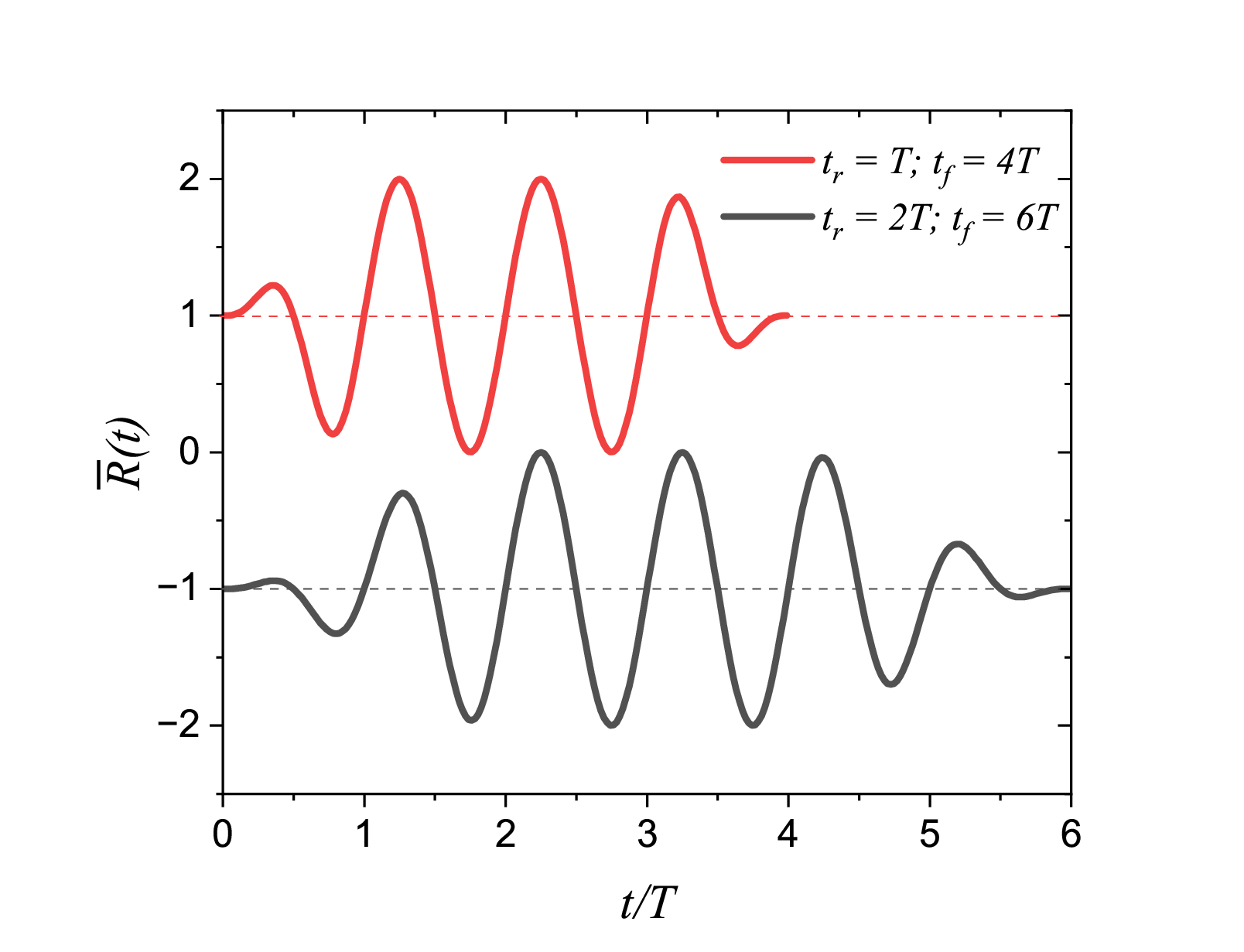}
\caption{Normalized displacement $\bar R(t)=[R(t)-R_0]/A$ versus $t/T$. Red and black curves show the $(t_r,t_f)=(T,4T)$ and $(2T,6T)$ protocols, shifted by $+1$ and $-1$, respectively. Dashed lines mark $R(t)=R_0$.}
\label{R:evolution}
\end{figure}

Figure \ref{R:evolution} illustrates the prescribed nuclear motion for two choices of ramp duration and total forcing time. Our analysis is restricted to $0\le t\le t_f$, including the entrance ramp, the full-amplitude interval, and the exit ramp. Thus $t_f$ defines both the end of the applied forcing and the final observation time. For $t>t_f$, the ionic positions remain fixed at $X_L=-R_0/2$ and $X_R=R_0/2$.

\subsection{Absorbing boundary}
The computational domain is $\mathcal D=[-L/2,L/2)$.
We use a two-sided quadratic complex absorbing potential (CAP),
defined by
\begin{equation}
W(x)=\eta[\max(0,|x|-x_{\mathrm{CAP}})]^2,\qquad \eta>0,
\label{absorber}
\end{equation}
where $\eta$ has units of hartree/bohr$^2$. The two-electron wave function evolves according to
\begin{equation}
\ii\partial_t\Psi_2=[\mathcal{H}(t)-\ii W(x_1)-\ii W(x_2)]\Psi_2.
\label{eq:tdse_cap}
\end{equation}
Quadratic complex absorbers have also been employed in two-particle escape calculations~\cite{Dobrzyniecki2021}. The use of a negative imaginary potential follows the general CAP framework~\cite{Muga2004}. The absorbing layer has width $L/2-x_{\mathrm{CAP}}$ on each side. Its strength, position, and width require convergence checks.

The propagated wave function is not renormalized. Its norm $p_2=\iint_{\mathcal D^2}|\Psi_2|^2\,\dd x_1\dd x_2$ is the probability that neither electron has yet been absorbed. It includes outgoing amplitude anywhere in the box. All observables reported below are evaluated directly from
the propagated two-electron wave function $\Psi_2(t)$.

\subsection{Two-electron spatial occupancy}

To quantify whether the electronic pair remains near the
molecule, we define a fixed spatial region
$\mathcal I_c=[-x_c,x_c]$, centered at the nuclear midpoint.
The probability of finding both electrons inside this region is
\begin{equation}
Q_2(t;x_c)=
\iint_{\mathcal I_c\times\mathcal I_c}
|\Psi_2(x_1,x_2;t)|^2\,\dd x_1\dd x_2.
\label{eq:Q2}
\end{equation}
The integration covers the square
$\mathcal I_c\times\mathcal I_c$ in the two-electron
configuration space, so a configuration contributes only
when both electronic coordinates lie inside the cut.

We use $x_c=10$ and $15$~bohr, both within the nonabsorbing
region. The cuts remain fixed while the nuclei move.
Whereas $p_2(t)$ counts the probability that neither electron
has been absorbed anywhere in the computational box,
$Q_2(t;x_c)$ additionally requires both electrons to lie
near the molecule, and therefore satisfies
$0\leq Q_2(t;x_c)\leq p_2(t)$.
Unlike the norm $p_2$, the occupancy $Q_2$ can increase
when electronic probability returns through the analysis
boundary.

Spatial occupancy does not determine whether the electrons
are bound: bound-state tails can extend beyond the cut,
and outgoing density can remain inside it for a finite time.
Thus, depletion of $Q_2$ measures finite-time loss of joint
occupancy rather than an asymptotic ionization yield.
Below, $Q_2$ also provides the selection probability for
the conditional entropy and ground-state fidelity,
evaluated using the same spatial region.

\subsection{Conditional entanglement and natural occupations}
\label{condentan}
For a pure bipartite state, the entropy of either reduced density operator quantifies its entanglement in the specified partition~\cite{Horodecki2009}. For identical electrons, the choice of particle or orbital
partition requires additional care, as does the treatment of exchange
and spin~\cite{Tichy2011,AlivertiPiuri2024,Ding2021}. The normalized state conditioned on both electrons being inside is
\begin{equation}
\Phi_{\mathrm{in}}=\frac{\chi_c(x_1)\chi_c(x_2)\Psi_2}{\sqrt{Q_2}}.
\end{equation}
Here $\chi_c(x)$ is the indicator function of the internal region $\mathcal I_c=[-x_c,x_c]$:
\begin{equation}
\chi_c(x)=\begin{cases}
1,& |x|\le x_c,\\
0,& |x|>x_c.
\end{cases}
\label{eq:indicator}
\end{equation}
Thus $\chi_c(x_1)\chi_c(x_2)$ retains the wave function only when both electronic coordinates lie inside $\mathcal I_c$ and sets it to zero otherwise. The  division by $\sqrt{Q_2}$  normalizes the state conditioned on this joint event. 
For this normalized state $\Phi=\Phi_{\mathrm{in}}$, the spatial one-electron reduced operator is
\begin{equation}
\rho_\Phi(x,x')=\int\Phi(x,y)\Phi^*(x',y)\,\dd y,\qquad\Tr\rho_\Phi=1.
\end{equation}
In the natural-orbital representation~\cite{Piris2024,Lowdin1955}, its eigenvectors are spatial natural orbitals and its eigenvalues satisfy $\lambda_k\ge0$ and $\sum_k\lambda_k=1$. 
The eigenvalues can equivalently be obtained from a Schmidt decomposition of the normalized spatial state~\cite{Horodecki2009},
\begin{equation}
\Phi(x_1,x_2)=\sum_k\sqrt{\lambda_k}\,u_k(x_1)v_k(x_2),\qquad\rho_\Phi=\sum_k\lambda_k|u_k\rangle\langle u_k|.
\end{equation}
 The conditional spatial electron--electron entropy is then defined as
\begin{equation}
S_{ee}^{\mathrm{in}}=-\sum_k\lambda_k^{\mathrm{in}}\ln\lambda_k^{\mathrm{in}}.
\end{equation}

A  nonzero spatial particle entropy can persist at large separation even when the overlap and direct interaction of the fragments become negligible. This must not be equated with operational entanglement between distinguishable fragments~\cite{Tichy2011,Esquivel2011}. More than two appreciable eigenvalues can produce larger entropies, with no universal saturation value fixed by the two-electron particle number.

Our primary entanglement diagnostic is $S_{ee}^{\mathrm{in}}$, interpreted together with its selection probability $Q_2$. The use of spatial selection should be distinguished from other local configuration-space entropies~\cite{Christov2023}. It describes entanglement in the subensemble with both electrons inside, not entanglement of the complete open state. It may increase while $Q_2$ decreases. It is undefined for $Q_2=0$ and numerically delicate at small weights. Our implementation returns an undefined value at weights $\le10^{-14}$. It should be mentioned that presence inside the cut does not guarantee electronic binding.

\subsection{Conditional ground-state fidelity}
The conditional entropy describes the correlations within
the electronic pair, but does not tell us how closely its
state resembles the ground state at the current nuclear
geometry. To examine this complementary aspect, we compare
the evolving wave function with the instantaneous electronic
ground state.

At each sampled time $t$, the separation $R(t)$ defines
a static reference problem whose lowest spin-singlet
eigenstate is denoted by $\Psi_{\mathrm{gs}}[R(t)]$.
This reference is calculated on the same spatial grid
as the evolving state, with the absorbing potential omitted.
We then restrict both states to the region
$\mathcal I_c=[-x_c,x_c]$ and normalize them within it,
so that the comparison refers to the same spatial selection
used for the entropy.

Writing $P_c=\chi_c(x_1)\chi_c(x_2)$ for this spatial
projection, we define the conditional ground-state fidelity as
\begin{equation}
F_{\mathrm{gs}}^{\mathrm{in}}(t)=
\frac{
\left|\left\langle \Psi_{\mathrm{gs}}[R(t)]
\middle| P_c \middle| \Psi_2(t)\right\rangle\right|^2
}{
\left\langle \Psi_{\mathrm{gs}}[R(t)]
\middle| P_c \middle| \Psi_{\mathrm{gs}}[R(t)]\right\rangle
\left\langle \Psi_2(t)
\middle| P_c \middle| \Psi_2(t)\right\rangle
}.
\label{eq:conditional_gs_fidelity}
\end{equation}
The second factor in the denominator is $Q_2(t;x_c)$. A value near unity means that the normalized projected states are close up to a global phase.  Both the fidelity and entropy characterize the selected pair and must be interpreted together with $Q_2$.

\subsection{Numerical evaluation}
\label{sec:numerical}

We represent the electronic wave function on a uniform Fourier
grid with $L=100$~bohr, $\Delta x=0.25$~bohr, and $N_x=400$.
Fast Fourier transforms evaluate the kinetic-energy
operator~\cite{Kosloff1988}, and the potentials act pointwise.
The CAP attenuates outgoing amplitude before it reaches the
periodic boundaries.

The initial ground state is prepared without absorption by symmetric
split-operator imaginary-time propagation. We normalize after each
step, use successive increments of $0.04$, $0.01$, and $0.002$~a.u.,
and test the weighted change between normalized iterates against
$10^{-11}$, subject to iteration limits. For the ground-state
references, we use SciPy's \texttt{eigsh} to compute the lowest
spatial singlet at each sampled geometry on the same grid with
the CAP omitted. We evaluate the conditional fidelity every
$0.2$~a.u.\ from $t=0$. Static and time-dependent conditional
entropies use the same spatial cutoff and quadrature.

Real-time propagation uses classical fourth-order Runge--Kutta
without renormalization, with the ionic potentials evaluated at
the corresponding stage times. Each interval $\Delta t=0.02$~a.u.\
is divided into the fewest equal substeps of length
$h=\Delta t/n_s$ satisfying
$h\leq\min\{1/\Lambda,h_{\max}\}$ and $h\omega\leq0.1$,
with $h_{\max}=0.005$~a.u.\ by default. Here
\begin{equation}
\Lambda=T_{\max}
+2\bigl(a^{-1/2}+b^{-1/2}\bigr)+c^{-1/2}+2\max_x W(x),
\end{equation}
where $T_{\max}$ is the largest two-electron kinetic energy on
the grid and the remaining terms bound the potential and
absorber contributions.

At the spatial cut, each cell
$C_i=[x_i-\Delta x/2,x_i+\Delta x/2]$ contributes its fraction
$w_i^{(c)}=|C_i\cap[-x_c,x_c]|/\Delta x$ to the inside region
and $1-w_i^{(c)}$ to the outside region. We use the same weights
in the occupancy
$Q_2=(\Delta x)^2\sum_{ij}w_i^{(c)}w_j^{(c)}|\Psi_{2,ij}|^2$
and in the normalized coefficient matrix
\begin{equation}
C_{ij}^{\mathrm{in}}=
\frac{\Delta x\sqrt{w_i^{(c)}w_j^{(c)}}\,\Psi_{2,ij}}{\sqrt{Q_2}}.
\label{eq:conditional_matrix}
\end{equation}
For $Q_2>0$, the squared singular values of $C^{\mathrm{in}}$
are the natural occupations $\lambda_k$ of the trace-one
one-electron reduced density matrix~\cite{Horodecki2009,Lowdin1955}.
All positive occupations enter the entropy.

\section{Results and discussion}
\label{sec:results}

\subsection{Two-electron occupancy at the end of the drive}
\label{sec:occupancy_end}

For each driving protocol, we prepare the electronic ground state
at the equilibrium separation $R_0$ and propagate it under the
prescribed nuclear motion given by Eq.~\eqref{eq:R}.
In all simulations
reported below, we use the quadratic complex absorbing potential
defined in Eq.~\eqref{absorber}, with $x_{\mathrm{CAP}}=30$~bohr and
$\eta=0.01$~hartree/bohr$^2$, giving a $20$~bohr
absorbing layer on each side. Representative calculations
repeated with $x_{\mathrm{CAP}}=40$~bohr, keeping all
other parameters fixed, showed no discernible changes
at the resolution of the figures. This comparison tests
sensitivity to absorber placement over the observation
interval.

\begin{figure}[htbp]
\centering
\includegraphics[width=1\textwidth]{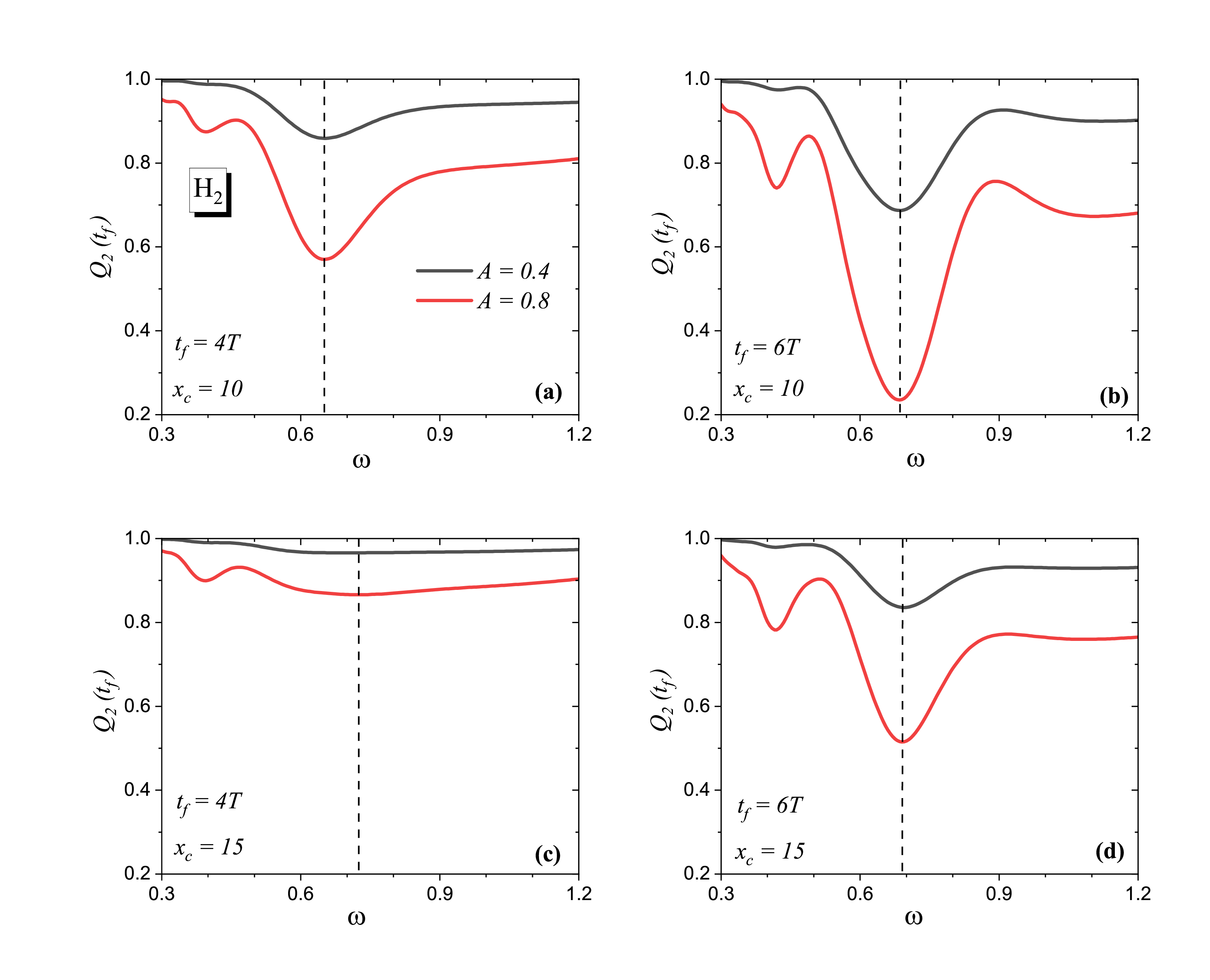}
\caption{End-of-drive two-electron occupancy $Q_2(t_f)$ versus driving frequency $\omega$ for $\mathrm{H}_2$. Dark and red curves denote $A=0.4$ and $0.8$~bohr. Left and right columns use $(t_r,t_f)=(T,4T)$ and $(2T,6T)$, with $T=2\pi/\omega$; top and bottom rows use $x_c=10$ and $15$~bohr. Vertical dashed lines mark the broad minima for $A=0.8$~bohr.}
\label{H2:1}
\end{figure}

\begin{figure}[htbp]
\centering
\includegraphics[width=1\textwidth]{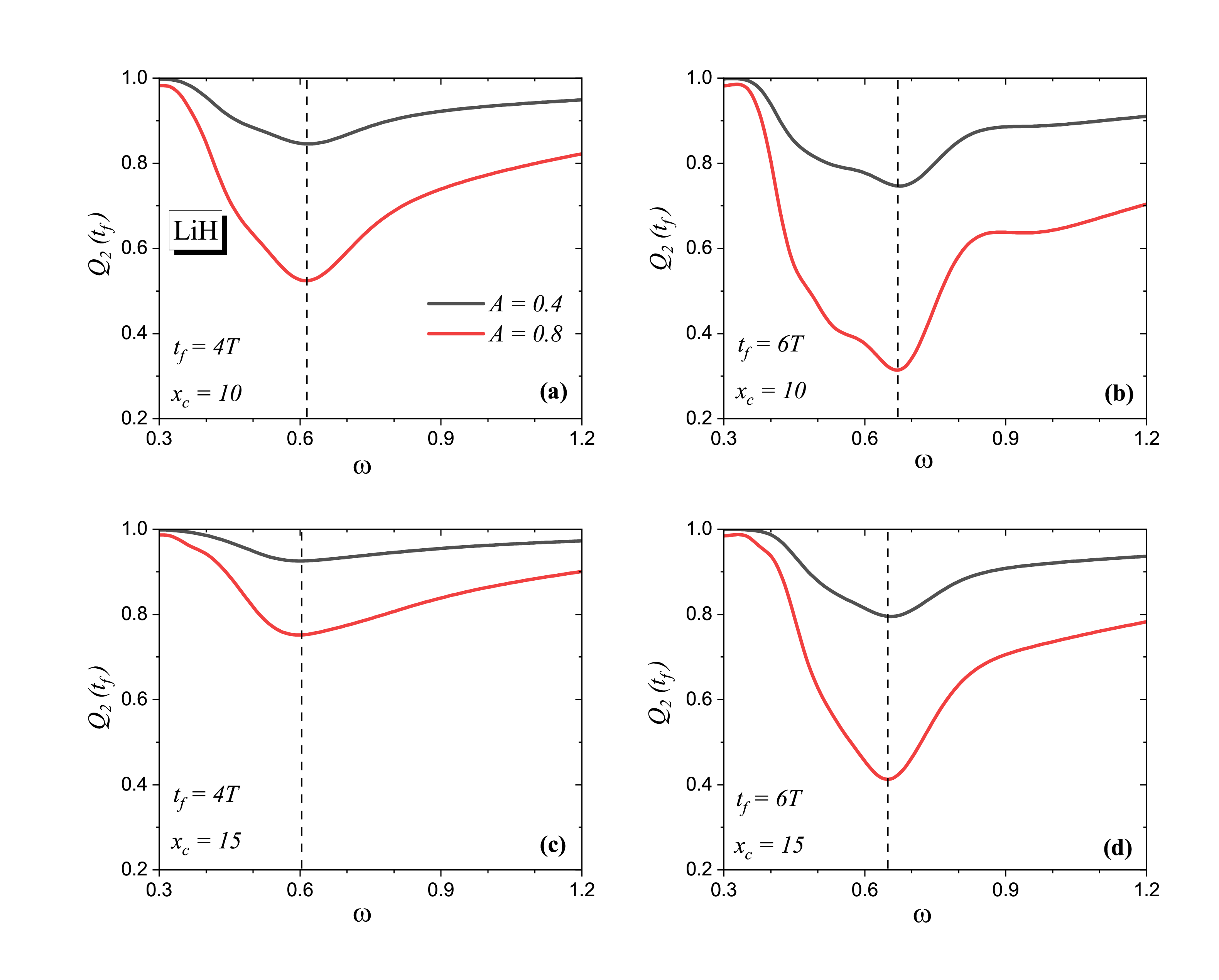}
\caption{End-of-drive two-electron occupancy $Q_2(t_f)$ versus driving frequency $\omega$ for $\mathrm{LiH}$. Dark and red curves denote $A=0.4$ and $0.8$~bohr. Left and right columns use $(t_r,t_f)=(T,4T)$ and $(2T,6T)$, with $T=2\pi/\omega$; top and bottom rows use $x_c=10$ and $15$~bohr. Vertical dashed lines mark the broad minima for $A=0.8$~bohr.}
\label{LiH:1}
\end{figure}

Since the nuclei return to their initial positions at $t_f$, we can
compare the electronic response to different driving protocols at
the same final geometry within each model. Figures~\ref{H2:1}
and~\ref{LiH:1} show the end-of-drive occupancy $Q_2(t_f;x_c)$
[Eq.~\eqref{eq:Q2}] as a function of $\omega$ for modulation
amplitudes $A=0.4$ and $0.8$~bohr. We consider the two protocols
illustrated in Fig.~\ref{R:evolution}:
$t_f=4T$ with $t_r=T$, and $t_f=6T$ with $t_r=2T$.
Both have a full-amplitude stage lasting $2T$, while
the longer protocol doubles the duration of each ramp.

In Fig.~\ref{H2:1}, for $\mathrm{H}_2$ at $A=0.8$~bohr, the dependence on the analysis
boundary is particularly clear in the $4T$ protocol
[Fig.~\ref{H2:1}(a,c)]. Increasing $x_c$ from $10$ to $15$~bohr
raises the minimum of $Q_2$ from about $0.57$ to $0.87$ and shifts it
from $\omega\simeq0.65$ to the broad valley around $0.72$--$0.73$~a.u. In the $6T$ protocol [Fig.~\ref{H2:1}(b,d)], the minimum is deeper
at both cuts. This protocol combines longer ramps
with a longer total observation time.
 The minima then occur near the same frequency,
$\omega\simeq0.69$~a.u., where $Q_2$ falls to approximately $0.23$
and $0.51$ at the inner and outer cuts, respectively. This difference corresponds to configurations with both
electrons inside the larger region and at least one
outside the smaller one.

In Fig.~\ref{LiH:1}, for $\mathrm{LiH}$, the main minimum is already pronounced at
$x_c=15$~bohr in the $4T$ protocol, where $Q_2$ reaches approximately
$0.75$ at the larger amplitude [Fig.~\ref{LiH:1}(c)]. Increasing $A$
from $0.4$ to $0.8$~bohr deepens the main minimum at both cuts for
both models. The comparison at $A=0.8$~bohr is especially revealing
for the $6T$ protocol. At $x_c=10$~bohr, the lowest $Q_2$ across the
scan is smaller for $\mathrm{H}_2$ than for $\mathrm{LiH}$
($0.23$ versus $0.31$). At $x_c=15$~bohr, the ordering reverses,
with minima of $0.51$ for $\mathrm{H}_2$ and $0.41$ for
$\mathrm{LiH}$. Thus, which model exhibits the strongest depletion
of two-electron occupancy depends on the spatial region used to
measure it.

These minima reflect the combined effects of electronic
excitation and spatial redistribution. The moving ionic
potentials can transfer energy to the electrons, with an
efficiency that depends on the driving frequency and the
evolving electronic state. Increasing $\omega$ also shortens
the protocol, leaving less time for density to reach the
analysis boundary. The shift of the minimum with $x_c$,
particularly for $\mathrm{H}_2$ in the $4T$ protocol,
shows that the observed frequency dependence also involves
transport across the chosen boundary. The minima therefore
cannot be identified with specific electronic resonances
from these occupancy scans alone.

The frequencies at which the drive depletes $Q_2$ most strongly,
$\omega\simeq0.60$--$0.73$~a.u., exceed $\omega_{\mathrm{vib}}$ by
factors of about $50$ for $\mathrm{H}_2$ and $100$ for $\mathrm{LiH}$.
The corresponding peak rates of change of the internuclear separation,
$A\omega\simeq0.5$~a.u., are far larger than those of thermal or
vibrationally excited nuclei. These frequencies lie instead on the
scale of the electronic energies of the models; for comparison, the
model atomic ionization potentials are $0.476$ and $0.776$~hartree.
The protocol is therefore not intended to represent free vibrational
motion. It is a controlled way of imposing the same time-dependent
electronic Hamiltonian during every full-amplitude cycle, so that
differences between successive passages through the same $R$ and
$\dot R$ can be attributed to the electronic state carried over from
earlier cycles rather than to differences in the driving. The lower
frequency $\omega=0.10$~a.u., still well above $\omega_{\mathrm{vib}}$,
serves in Sec.~\ref{sec:geometry_entropy} as a reference case in which
the conditional state remains close to the instantaneous ground state.

\subsection{Time evolution at the occupancy minima}
\label{sec:time_minima}

\begin{figure}[htbp]
\centering
\includegraphics[width=1\textwidth]{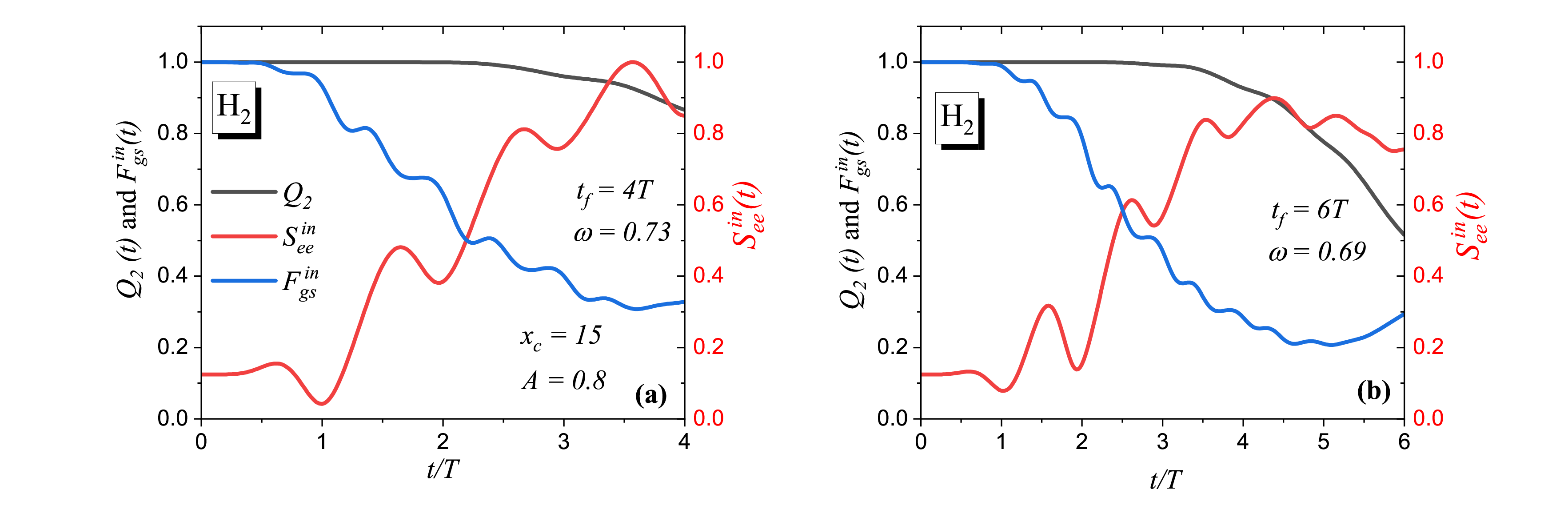}
\includegraphics[width=1\textwidth]{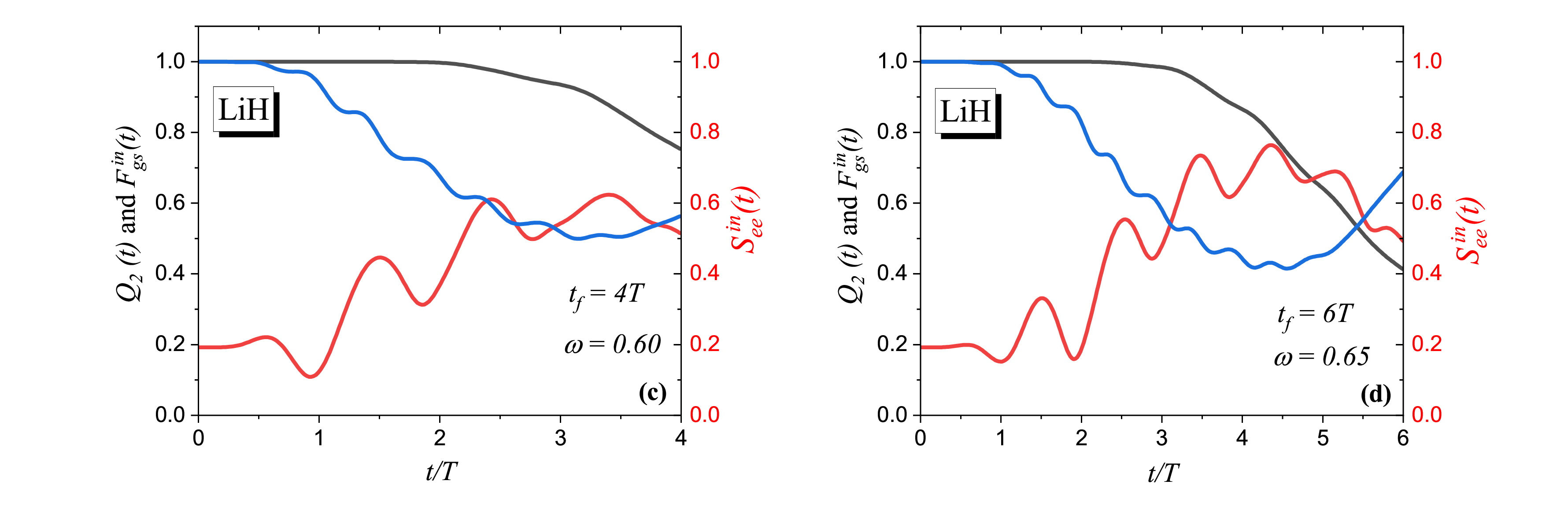}
\caption{Time evolution of $Q_2$ (black), conditional
ground-state fidelity $F_{\mathrm{gs}}^{\mathrm{in}}$
(blue), and conditional entropy $S_{ee}^{\mathrm{in}}$
(red, right axes, in nats), for $A=0.8$~bohr and
$x_c=15$~bohr. Top and bottom rows show $\mathrm{H}_2$
and $\mathrm{LiH}$, with $4T$ and $6T$ protocols in
the left and right columns. Panels (a)--(d) use
$\omega=0.73$, $0.69$, $0.60$, and $0.65$~a.u.,
selected at the occupancy minima. Time is given in
units of $T=2\pi/\omega$.}
\label{fig6}
\end{figure}

For each molecule and driving protocol, we select the frequency
that minimizes the final occupancy $Q_2(t_f)$ for $A=0.8$~bohr
and $x_c=15$~bohr [Figs.~\ref{H2:1}(c,d) and~\ref{LiH:1}(c,d)].
Figure~\ref{fig6} follows the occupancy $Q_2(t)$, the conditional
ground-state fidelity $F_{\mathrm{gs}}^{\mathrm{in}}(t)$, and the
conditional entanglement entropy $S_{ee}^{\mathrm{in}}(t)$
throughout the drive. The normalized time
$t/T$, with $T=2\pi/\omega$, aligns the cycles of the prescribed
motion across the four panels. The selected frequencies are $\omega=0.73$ and $0.69$~a.u.\ for $\mathrm{H}_2$ in the $4T$ and $6T$ protocols, and $0.60$ and $0.65$~a.u.\ for $\mathrm{LiH}$, respectively.  Since each panel uses its own period, equal $t/T$ does not imply equal elapsed physical time. 

The fidelity decreases substantially before appreciable depletion
of the joint occupancy. For example, in the $4T$ protocol for
$\mathrm{LiH}$ [Fig.~\ref{fig6}(c)], the fidelity has already
fallen to about $0.67$ by $t/T\simeq2$, while $Q_2(t)$ remains
close to unity. The two electrons are therefore still very likely
to be found inside the cut at a time when their conditional state
already differs markedly from the instantaneous ground state.

The conditional entropy varies nonmonotonically,
while the fidelity generally decreases during the early cycles. A reduction in
ground-state overlap thus accompanies both increases and decreases
in the entropy of the pair. At later times, the fidelity can
partly recover while the occupancy continues to fall, as seen
near the end of the $\mathrm{LiH}$ traces. This is a recovery of conditional overlap, not evidence of relaxation of the complete state: both coherent evolution and changes in the spatially selected component can affect the normalized fidelity. These time traces
distinguish the probability of finding both electrons inside the
cut, the overlap of their conditional state with the ground state,
and the entanglement within that conditional state. 

\subsection{Geometry dependence and cycle-resolved trajectories}
\label{sec:geometry_entropy}

\begin{figure}[htbp]
\centering
\includegraphics[width=1\textwidth]{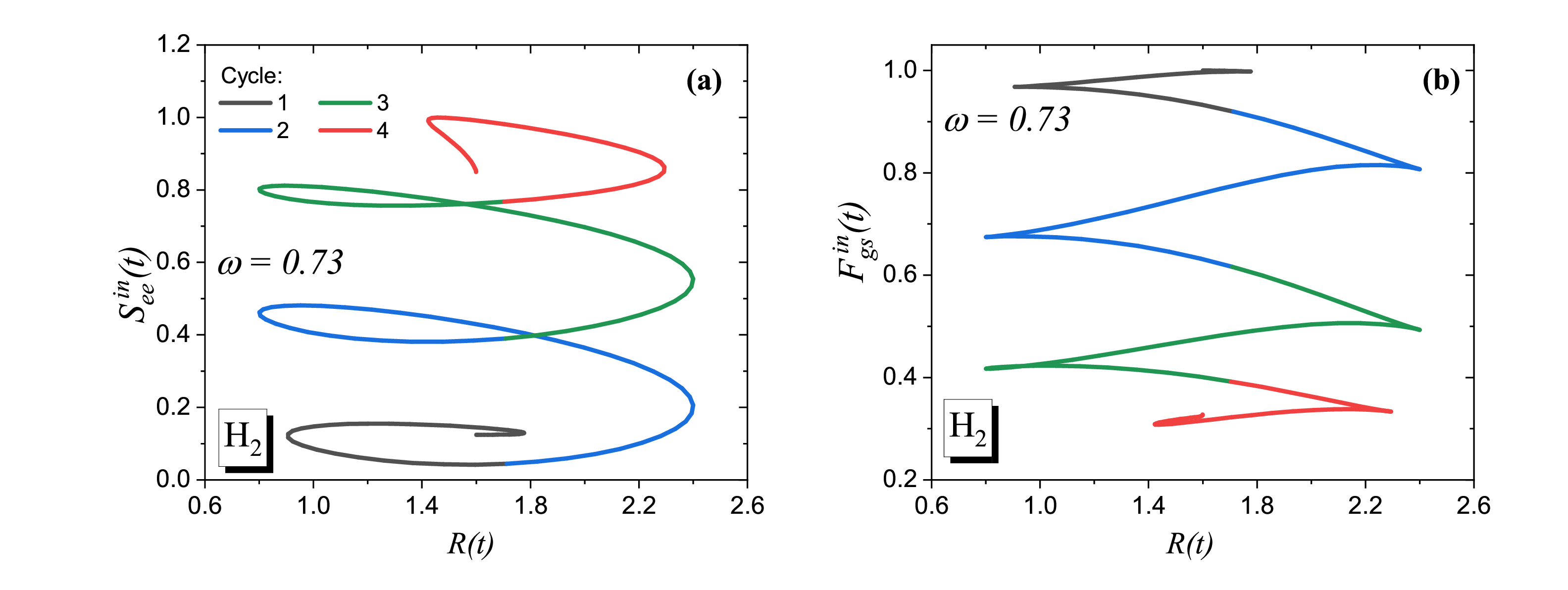}
\includegraphics[width=1\textwidth]{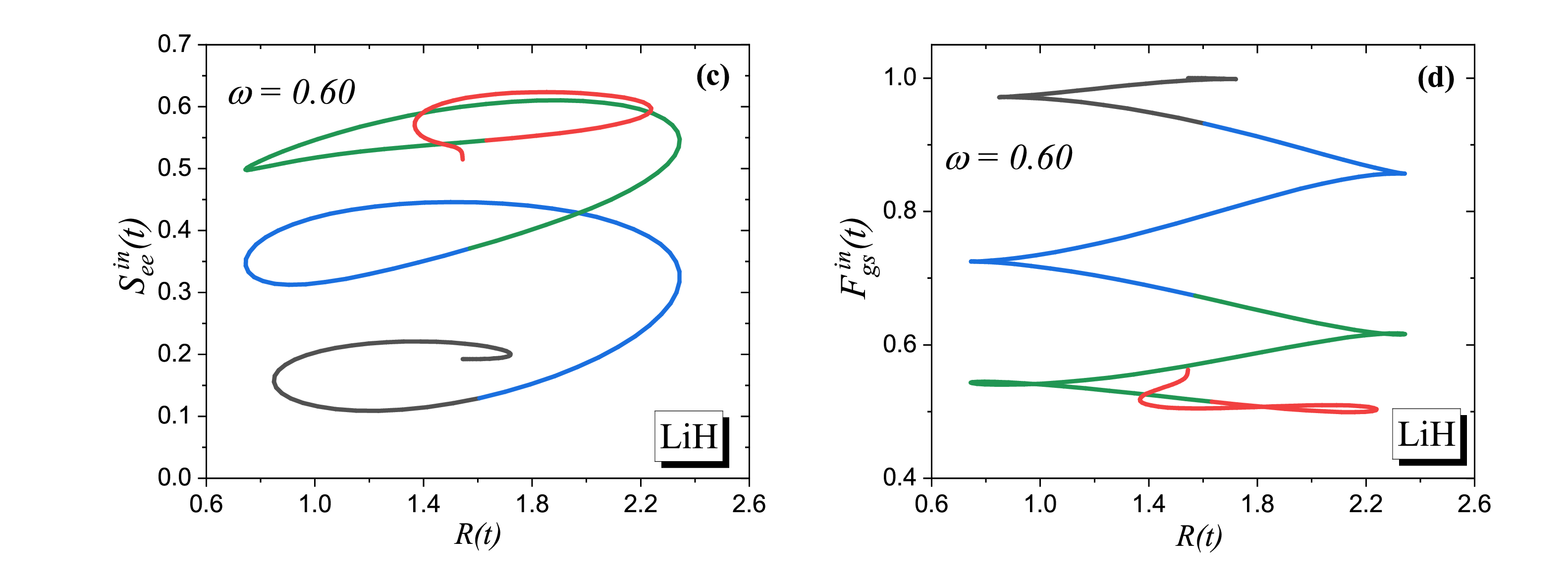}
\includegraphics[width=1\textwidth]{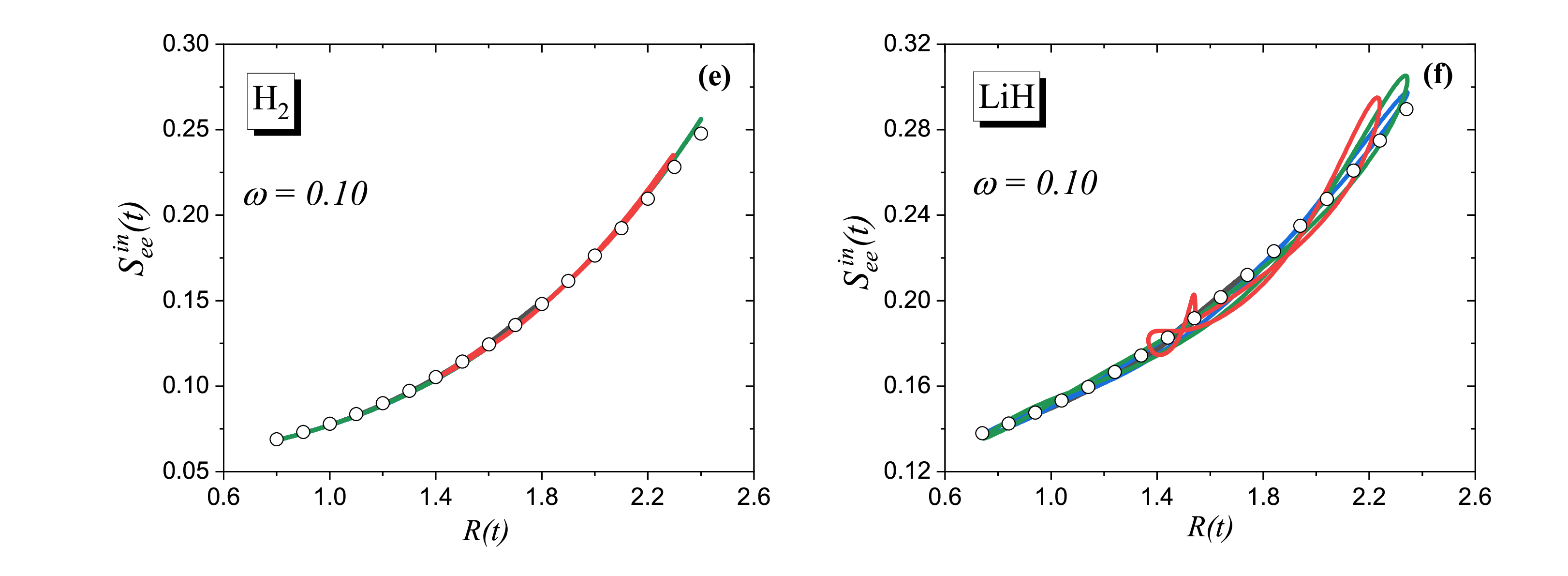}
\caption{Conditional entropy $S_{ee}^{\mathrm{in}}$ (nats)
and fidelity $F_{\mathrm{gs}}^{\mathrm{in}}$ versus
$R$ (bohr), for $4T$, $A=0.8$~bohr, and $x_c=15$~bohr.
Panels (a,b) show $\mathrm{H}_2$ at $\omega=0.73$~a.u.,
and (c,d) show $\mathrm{LiH}$ at $0.60$~a.u.
Panels (e,f) show their entropies at $\omega=0.10$~a.u.,
with circles marking static ground-state values.
Black, blue, green, and red denote cycles 1--4.
Vertical scales differ.}
\label{fig7}
\end{figure}

 We next use
the internuclear separation as the horizontal coordinate to compare
the conditional entropy and fidelity at repeated passages through
the same geometry.
Figure~\ref{fig7} plots the conditional entropy and fidelity
against the instantaneous separation $R(t)$ for the $4T$
protocol, with $A=0.8$~bohr and $x_c=15$~bohr. Colors identify
the four cycles of the prescribed motion. For the frequencies
selected by the final-occupancy minima, panels (a,b) show
$\mathrm{H}_2$ at $\omega=0.73$~a.u., and panels (c,d) show
$\mathrm{LiH}$ at $\omega=0.60$~a.u. Their time traces appear
in Figs.~\ref{fig6}(a) and~\ref{fig6}(c), respectively.
Panels (e,f) show the conditional entropy for both molecules
at $\omega=0.10$~a.u.

At the two higher frequencies, the entropy traces form loops
showing that expansion and compression can yield different entropies
at the same separation. The traces also shift between cycles,
most clearly for $\mathrm{H}_2$ in Fig.~\ref{fig7}(a).
The fidelity panels show that repeated passages through the same
$R$ also yield different overlaps with the same ground-state
reference. Cycles 2 and 3 both lie in the full-amplitude stage, so
at corresponding phases they have the same $R$ and $\dot R$. Their
differing entropies and fidelities therefore reveal changes in the
conditional electronic state from one cycle to the next under
the same nuclear motion.

At $\omega=0.10$~a.u., the open circles in Figs.~\ref{fig7}(e,f)
show the conditional entropy of the electronic ground state at
fixed separations, evaluated with the same spatial cut. This static comparison follows earlier studies of how electronic entanglement varies with internuclear separation~\cite{Esquivel2011,Christov2023}. The four
$\mathrm{H}_2$ traces nearly collapse onto a common curve and
closely follow this reference over the sampled range. For
$\mathrm{LiH}$, the reference captures the overall increase in
entropy with separation, with a small loop near $R\simeq1.5$~bohr
and more visible differences between the expansion and compression
branches near the largest separations. The minimum conditional
fidelity for $\mathrm{LiH}$ at this frequency is approximately
$0.995$ over the four cycles. The residual differences in entropy
thus coexist with a high overlap with the instantaneous ground
state throughout the sampled trajectory. A high fidelity constrains the distance between the selected pure states, but does not make their reduced-density-matrix spectra or entropies identical; the residual entropy differences need not contradict the large overlap.

\subsection{Population redistribution and phase sensitivity of the cycle-dependent entropy}
\label{subsec:population_phase}

\begin{figure}[htbp]
\centering
\includegraphics[width=0.95\textwidth]{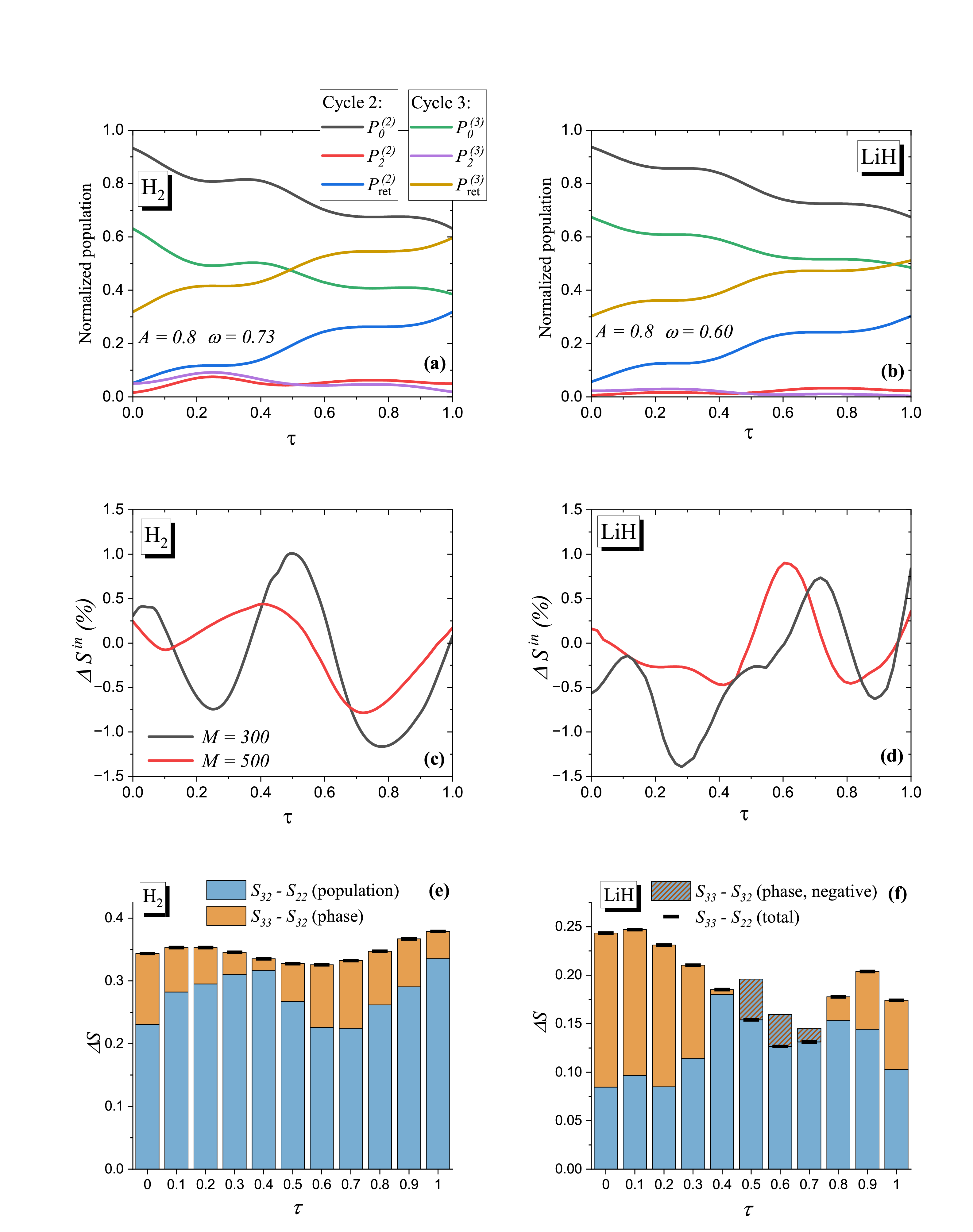}
\caption{Cycles~2 and~3 ($4T$, $A=0.8$~bohr, $x_c=15$~bohr) for
$\mathrm{H}_2$ (left, $\omega=0.73$~a.u.) and $\mathrm{LiH}$
(right, $\omega=0.60$~a.u.). (a,b) Populations normalized to $p_2$.
(c,d) Deviation of $\Delta S_M^{\mathrm{in}}$ from the full result
[Eq.~\eqref{eq:reconstructed_cycle_entropy_difference}].
(e,f) Population step $S_{32}-S_{22}$ (blue, including hatched part),
phase step $S_{33}-S_{32}$ (orange; hatched if negative), and total
$S_{33}-S_{22}$ (black ticks), in nats.}
\label{fig8}
\end{figure}

Figures~\ref{fig6} and~\ref{fig7} establish that the conditional state can depart from the instantaneous ground state and retain a dependence on preceding cycles. They do not determine which changes in the electronic superposition account for the entropy difference. In Figure~\ref{fig8} we address this question in three steps: resolving the instantaneous populations, checking an eigenstate reconstruction of the entropy difference, and exchanging coefficient magnitudes and relative phases between cycles. We examine both models under the $4T$ protocol with $A=0.8$~bohr and $x_c=15$~bohr, using $\omega=0.73$~a.u.\ for $\mathrm{H}_2$ and $0.60$~a.u.\ for $\mathrm{LiH}$, as in Fig.~\ref{fig7}(a--d).

Cycles 2 and 3 both lie in the full-amplitude stage.
Let $\tau\in[0,1]$ denote the normalized time within each cycle.
The corresponding time in cycle $j$ is
\begin{equation}
t_j(\tau)=(j-1+\tau)T,\qquad j\in\{2,3\},
\label{eq:matched_cycle_times}
\end{equation}
so at the same $\tau$ the two passages have the same internuclear
separation $R_\tau$ and the same rate of change of that separation. Let $\{\Phi_n(R_\tau)\}$ be the energy-ordered orthonormal spatial-singlet eigenstates of the Hermitian electronic Hamiltonian on the computational grid, with the CAP omitted. With $\Psi_2$ denoting the propagated two-electron wave function and $p_2(t)=\langle\Psi_2(t)|\Psi_2(t)\rangle$, we define
\begin{equation}
c_n^{(j)}(\tau)=\langle\Phi_n(R_\tau)|\Psi_2(t_j(\tau))\rangle,
\qquad P_n^{(j)}(\tau)=\frac{|c_n^{(j)}(\tau)|^2}{p_2(t_j(\tau))}.
\label{eq:cycle_resolved_populations}
\end{equation}
These populations are normalized to survival in the full box, not to joint occupancy of the inner region. In particular, $P_0^{(j)}$ is distinct from the conditional fidelity in Fig.~\ref{fig6}. We retain the first $M=500$ instantaneous spatial-singlet
eigenstates, ordered by increasing energy. We display
$n=0$ and $n=2$ separately because they have the two largest
individual populations in the cases examined. The remaining
retained populations are grouped into
\begin{equation}
P_{\mathrm{ret},M}^{(j)}=\sum_{\substack{0\le n<M\\n\notin\{0,2\}}}P_n^{(j)}.
\label{eq:remaining_retained_population}
\end{equation}
The retained states are finite-box electronic eigenstates and they are not assumed to be  bound molecular levels. 

Panels (a,b) of Fig.~\ref{fig8} show $P_0$, $P_2$, and
$P_{\mathrm{ret},500}$ for $\mathrm{H}_2$ and $\mathrm{LiH}$,
respectively. In both models, the ground-state population
is lower in cycle 3 for all values of \(\tau\) shown,
while the combined weight of the other retained levels
increases.
For $\mathrm{H}_2$ [panel (a)], comparing the two cycle
starts shows a decrease of $P_0$ from approximately $0.93$
to $0.63$ over one full-amplitude period. At  $\tau=0.25$, the cycle-to-cycle difference
is about $0.32$, mainly accompanied by increased weight
outside levels $n=0$ and $n=2$.
For $\mathrm{LiH}$ [panel (b)], the ground-state population
also decreases between cycles, while
$P_{\mathrm{ret},500}$ increases. The population of
$n=2$ remains smaller than in $\mathrm{H}_2$, and the
redistribution is predominantly into the other retained
levels. Near the end of cycle 3, their combined population
becomes comparable to that of the ground state.
Thus, both models exhibit population redistribution
between passages with the same nuclear separation and
velocity. These populations characterize changes in the
electronic superposition, but do not determine its
conditional entropy without information about the
relative phases.

Before decomposing the entropy difference, we check how well a
finite set of instantaneous eigenstates represents it. For each
cycle we construct the truncated state
\begin{equation}
\Psi_M^{(j)}(\tau)=\sum_{n=0}^{M-1}c_n^{(j)}(\tau)\Phi_n(R_\tau),
\label{eq:cycle_state_reconstruction}
\end{equation}
restrict both electronic coordinates to $[-15,15]$~bohr, normalize
the result, and denote its conditional entropy by
$S_{ee,M}^{\mathrm{in},(j)}$. The reconstructed cycle-to-cycle
difference is
\begin{equation}
\Delta S_M^{\mathrm{in}}(\tau)=S_{ee,M}^{\mathrm{in},(3)}(\tau)-S_{ee,M}^{\mathrm{in},(2)}(\tau),
\label{eq:reconstructed_difference}
\end{equation}
and $\Delta S_{\mathrm{full}}^{\mathrm{in}}(\tau)$ is the
corresponding difference obtained from the propagated states
themselves. Panels (c,d) of Fig.~\ref{fig8} show the relative
deviation
\begin{equation}
\Delta S_M^{\mathrm{in}}(\%)(\tau)=100\,
\frac{\Delta S_M^{\mathrm{in}}(\tau)-\Delta S_{\mathrm{full}}^{\mathrm{in}}(\tau)}
{\Delta S_{\mathrm{full}}^{\mathrm{in}}(\tau)}
\label{eq:reconstructed_cycle_entropy_difference}
\end{equation}
for $M=300$ and $500$. Over the cycle, $\Delta S_{\mathrm{full}}^{\mathrm{in}}$
lies between about $0.12$ and $0.38$~nats [black ticks in
Fig.~\ref{fig8}(e,f)], so the denominator of
Eq.~\eqref{eq:reconstructed_cycle_entropy_difference} remains well
away from zero.

For both molecules and both truncations, the deviation stays within
$\pm1.5\%$. In $\mathrm{H}_2$ [Fig.~\ref{fig8}(c)], the $M=300$
reconstruction oscillates between about $-1.2\%$ and $+1.0\%$, with
its largest excursions near $\tau\simeq0.25$, $0.5$, and $0.8$.
Increasing $M$ to $500$ narrows this range to between about $-0.8\%$
and $+0.5\%$. In $\mathrm{LiH}$ [Fig.~\ref{fig8}(d)], the largest
$M=300$ deviation, about $-1.4\%$, occurs near $\tau\simeq0.3$; with
$M=500$ the deviation remains between about $-0.5\%$ and $+0.9\%$
over the whole cycle. The improvement is not uniform in $\tau$:
near $\tau\simeq0.6$ in $\mathrm{LiH}$, for example, the $M=500$
deviation exceeds the $M=300$ one. For both truncations the
deviation changes sign along the cycle, so the truncation does not
shift the entropy difference systematically in one direction. In
absolute terms, a $1\%$ deviation corresponds to at most about
$0.004$~nats. This is small compared with nearly all of the
population and phase steps in Fig.~\ref{fig8}(e,f). The exception
is the $\mathrm{LiH}$ phase step at $\tau=0.4$, which is only
about $0.003$~nats and thus only a few times larger than the
reconstruction error at that point. We therefore use $M=500$ for the
sensitivity tests that follow, and treat that particular step as
small rather than quantitatively resolved. Agreement of the entropy difference alone,
however, does not establish convergence of each reconstructed state
or of all its observables.

At each selected $\tau$, cycles 2 and 3 have the same
nuclear separation $R_\tau$. We expand both wave functions
in the same instantaneous eigenstates $\Phi_n(R_\tau)$, and
only their coefficients $c_n^{(2)}$ and $c_n^{(3)}$
differ. Writing $c_n^{(j)}=|c_n^{(j)}|e^{i\phi_n^{(j)}}$,
we construct
\begin{equation}
\Psi_{\ell j,M}(\tau)=\sum_{n=0}^{M-1}|c_n^{(\ell)}(\tau)|e^{i\phi_n^{(j)}(\tau)}\Phi_n(R_\tau),
\qquad \ell,j\in\{2,3\}.
\label{eq:population_phase_swapped_states}
\end{equation}
The first index identifies the cycle from which the
coefficient magnitudes are taken, and the second identifies
the cycle from which the phases are taken. We restrict each constructed state to the same inner region,
normalize it, and obtain its conditional entropy $S_{\ell j}^{\mathrm{in}}$
from its singular values. The diagonal entries $S_{22}^{\mathrm{in}}$
and $S_{33}^{\mathrm{in}}$ are the entropies of the two reconstructed
cycle states. The off-diagonal entries refer to test states assembled
from the magnitudes of one cycle and the relative phases of the other.
These replacements are comparisons between states at fixed $\tau$.
Using the same eigenvectors for both cycles fixes their relative
sign conventions in the comparison.
The resulting entropy changes characterize the swaps
within this chosen basis and the retained $M$ states.

What accounts for the increase in conditional entanglement from cycle~2
to cycle~3? In both molecules the ground-state population decreases
and weight shifts to other instantaneous eigenstates
[Fig.~\ref{fig8}(a,b)]. The entanglement entropy, however, is determined
by the natural occupations of the pair inside the molecular region.
These are the eigenvalues of its one-electron reduced density matrix.
Each energy eigenstate can contribute to several natural orbitals, and
different energy eigenstates can contribute amplitude to the same
two-electron configuration. The redistribution seen in panels (a,b)
therefore leaves open how much of the entropy increase it can explain.

Panels (e,f) of Fig.~\ref{fig8} answer this question by reconstructing the change between
cycles in two steps. Starting from the cycle-2 state, we first give
each energy component its cycle-3 magnitude while retaining its
cycle-2 phase. The resulting change, $S_{32}-S_{22}$, measures how
far the redistribution of populations takes the entropy toward its
cycle-3 value. We then introduce the cycle-3 phases at those updated
populations. This second step, $S_{33}-S_{32}$, gives the remaining
change needed to reach the black tick in each panel,
\[
S_{33}-S_{22}=(S_{32}-S_{22})+(S_{33}-S_{32}).
\]
A positive second step means that the population update alone
underestimates the entropy increase. A negative step means that it
overshoots the cycle-3 value.

In $\mathrm{H}_2$ [Fig.~\ref{fig8}(e)], the first step accounts for
most of the entropy increase at every sampled time. Even with the
earlier phases, the redistribution of electronic weight increases
the effective number of spatial Schmidt modes, $\exp(S_{ee}^{\rm in})$,
in the selected pair. Introducing the later phases increases that
number further, by a smaller amount. Thus, for these passages through
the same nuclear geometry, much of the change in entanglement can
already be recovered from the new magnitudes of the electronic
superposition.

In $\mathrm{LiH}$ [Fig.~\ref{fig8}(f)], the role of the phases changes
during the cycle. At $\tau=0$, the population update raises the entropy
by $0.086$ nats, and the subsequent phase update adds another
$0.160$ nats. The phase step also gives the larger increment at
$\tau=0.1$ and $0.2$. By $\tau=0.5$, the population update alone
raises the entropy by $0.198$ nats, already exceeding the
cycle-to-cycle increase of $0.154$ nats. Introducing the later
phases brings the entropy down by $0.044$ nats. This partial
cancellation also occurs at $\tau=0.6$ and $0.7$. The ground-state population decreases between cycles at both early
and intermediate times, yet the same trend leads to two different
predictions for the conditional entanglement. In $\mathrm{LiH}$,
updating the populations while retaining the earlier phases
underestimates the entropy increase at $\tau=0$, $0.1$, and $0.2$,
and overestimates it at $\tau=0.5$, $0.6$, and $0.7$. The later
phases reinforce the increase in the first group of passages and
partly reverse it in the second. In $\mathrm{H}_2$, by comparison,
the population update already recovers most of the increase at all
eleven sampled times. Thus, even when the direction of population
transfer is known, its ability to account for the entanglement
change can vary over a single driving cycle.

\begin{figure}[htbp]
\centering
\includegraphics[width=0.95\textwidth]{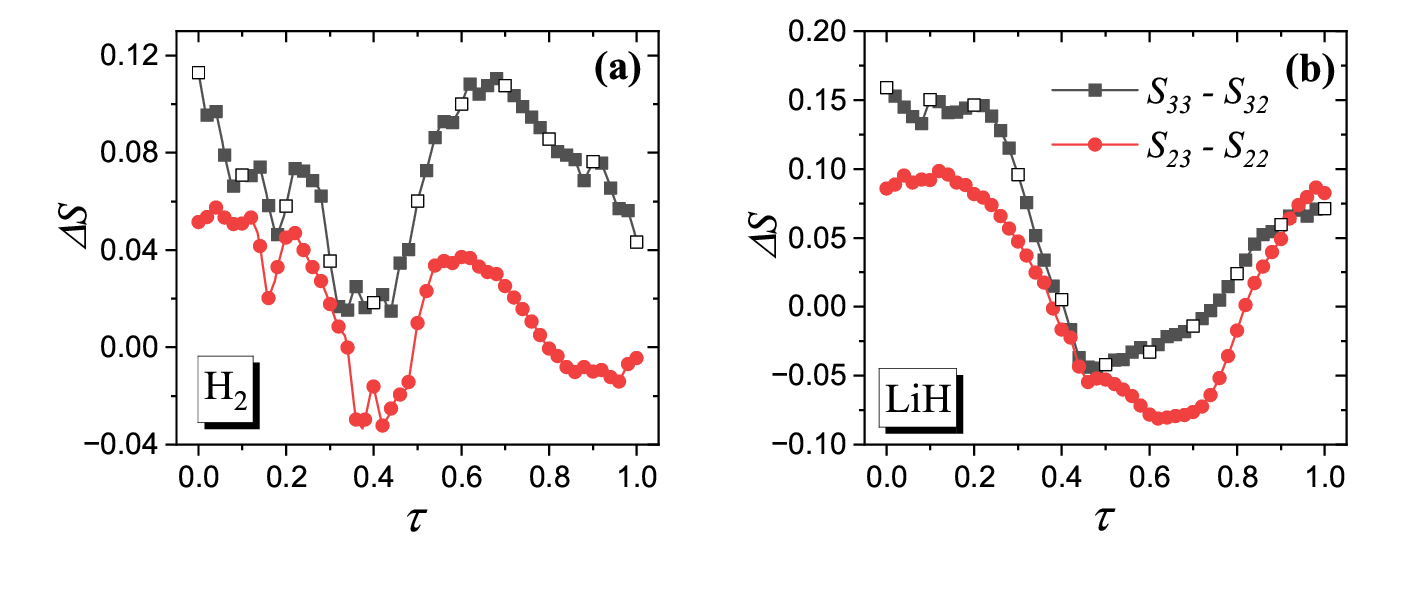}
\caption{Conditional entropy change $\Delta S$ (nats) upon replacing
cycle-2 phases with cycle-3 phases in (a) $\mathrm{H}_2$ and
(b) $\mathrm{LiH}$ under the conditions of Fig.~\ref{fig8}, sampled every
$\Delta\tau=0.02$. Red circles show $S_{23}-S_{22}$ at fixed cycle-2
populations. Black squares show $S_{33}-S_{32}$ at fixed cycle-3
populations; open squares mark $\tau=0,0.1,\ldots,1$, where
$S_{33}-S_{32}$ equals the phase step shown in Fig.~\ref{fig8}(e,f).
Lines guide the eye. Vertical scales differ.}
\label{fig9}
\end{figure}

Figure~\ref{fig9} shows how the populations of the instantaneous
electronic eigenstates affect the entropy response to a change in
relative phases. At each $\tau$, we replace the cycle-2 phases
with those of cycle~3 while keeping the populations fixed.
We perform this replacement with the populations of each cycle,
obtaining $S_{23}-S_{22}$ for cycle~2 and $S_{33}-S_{32}$ for
cycle~3.
The two responses can differ because the populations determine
the weight of the interference terms. After spatial projection,
the contribution of a pair of eigenstates $m$ and $n$ to the
one-electron reduced density matrix is weighted by
$|c_m||c_n|\exp[i(\phi_m-\phi_n)]$ before normalization.
Changing the populations changes the factors $|c_m||c_n|$.
The same phase replacement can therefore redistribute the natural
occupations differently for the two sets of populations, even
at the same nuclear geometry and under the same spatial selection.

In $\mathrm{H}_2$ [Fig.~\ref{fig9}(a)], replacing the relative
phases increases the conditional entropy at every sampled $\tau$
when the cycle-3 populations are held fixed. With the cycle-2
populations held fixed, the response becomes negative near
$\tau=0.4$ and again late in the cycle. Thus, the population
update accounts for most of the entropy increase between cycles
[Fig.~\ref{fig8}(e)] and also changes how the selected pair
responds to the later phases.

In $\mathrm{LiH}$ [Fig.~\ref{fig9}(b)], the phase replacement
increases the entropy for both sets of populations early in the
cycle and decreases it for both at intermediate times. Near
$\tau=0.4$, the response with the cycle-3 populations is close
to zero, while the response with the cycle-2 populations is
negative. This explains the small phase step in
Fig.~\ref{fig8}(f) near that point. The two curves exchange order
near the end of the cycle, showing that the later populations
can give either the larger or the smaller phase response,
depending on when the comparison is made.

The two figures thus answer complementary questions. Figure~\ref{fig8}
decomposes the cycle-to-cycle entropy change into a population step
followed by a phase step, showing how much of the change is already
recovered when only the populations are updated. Figure~\ref{fig9} applies
the same phase replacement to both sets of populations and shows that its
effect depends on which populations it acts upon. Therefore, at matched
nuclear configurations, the preceding electronic evolution shapes both the
entanglement of the selected pair and its response to changes in the
relative phases.

\section{Conclusions}
\label{sec:conclusions}

Successive cycles of a prescribed nuclear drive can produce
different conditional entanglement entropies at the same
internuclear separation and rate of change. We found this history
dependence in one-dimensional models of $\mathrm{H}_2$ and
$\mathrm{LiH}$ by comparing the electronic states conditioned on
finding both electrons in the same molecular region. At selected
rapid-driving frequencies, the conditional ground-state fidelity
drops substantially while the probability $Q_2$ of finding both
electrons in that region remains high. The retained pair can
therefore depart from the instantaneous ground state before
substantial spatial depletion occurs. At the lower frequency
$\omega=0.10$~a.u., the conditional entropy closely follows its
static reference in $\mathrm{H}_2$, and small cycle-dependent
deviations persist in $\mathrm{LiH}$.

To determine what accounts for the change in entanglement between
cycles, we reconstructed the two electronic states in a common
instantaneous basis of 500 spatial singlets and exchanged their
coefficient magnitudes and relative phases. In $\mathrm{H}_2$,
updating the populations while retaining the earlier phases
recovers most of the entropy increase at all eleven sampled times.
In $\mathrm{LiH}$, the population update alone underestimates
the increase early in the cycle and overestimates it at intermediate
times. 

Comparing the same phase replacement with the populations of each
cycle shows how this dependence arises. The change in populations
reweights the interference terms in the conditional one-electron
reduced density matrix, altering how a given phase change
redistributes the natural occupations. In $\mathrm{LiH}$, this
reweighting can leave the entropy nearly insensitive to a phase
replacement that lowers it with the earlier populations. The
electronic evolution from one cycle to the next thus changes both
the entanglement of the selected pair and how that entanglement
responds to its relative phases. The two effects are generally
nonadditive in the instantaneous basis used here.

These results motivate testing whether distinct nuclear trajectories
can prepare different amounts of conditional entanglement at the
same target geometry while keeping $Q_2$ high. Extending the analysis to coupled electron--nuclear dynamics would
test whether this history dependence persists when nuclear motion
responds to the evolving electronic state.



\begin{acknowledgments}
 The author thanks the Funda\c{c}\~ao de Amparo \`a Pesquisa e Inova\c{c}\~ao do Estado de Santa Catarina (FAPESC) for the financial support. 
\end{acknowledgments}

\end{document}